\documentclass[conference,10pt]{IEEEtran}
\IEEEoverridecommandlockouts

\usepackage{cite}
\usepackage{amsmath,amssymb}
\usepackage{graphicx}
\usepackage{booktabs}
\usepackage{xcolor}
\usepackage{url}
\usepackage{algorithm}
\usepackage{algpseudocode}
\usepackage{todonotes}

\usepackage{pbalance}

\graphicspath{{figures/}}

\newcommand{\PZX}{PandoraZX}
\newcommand{\fr}{\texttt{full\_reduce}}
\newcommand{\bs}{\texttt{basic\_simp}}
\newcommand{\fs}{\texttt{full\_simp}}
\algrenewcommand\algorithmicrequire{\textbf{Input:}}
\algrenewcommand\algorithmicensure{\textbf{Output:}}
\algnewcommand\algorithmicforeach{\textbf{foreach}}
\algdef{SE}[FOREACH]{ForEach}{EndForEach}[1]{\algorithmicforeach\ #1\ \algorithmicdo}{\algorithmicend\ \algorithmicforeach}
\newcommand{\sqlop}[1]{\textbf{\textit{#1}}} 
\makeatletter 
\newcommand{\LState}[1]{\State\parbox[t]{\dimexpr\linewidth-\ALG@thistlm}{\raggedright\hangindent=1em\hangafter=1 #1\strut}}
\makeatother
\newcommand{\timelimit}{240\,s}
\newcommand{\loadlimit}{80\,s}

\begin{document}
\bstctlcite{IEEEexample:BSTcontrol}

\title{PandoraZX: Scalable ZX-Calculus Simplification\\for Fault-Tolerant Quantum Compilation}

\author{
    \IEEEauthorblockN{Leo Niemikallio}
    \IEEEauthorblockA{\textit{Department of Computer Science}\\
        \textit{Aalto University}, Espoo, Finland}
    \and
    \IEEEauthorblockN{Ioana Moflic}
    \IEEEauthorblockA{\textit{Department of Computer Science}\\
        \textit{Aalto University}, Espoo, Finland}
    \and
    \IEEEauthorblockN{Alexandru Paler}
    \IEEEauthorblockA{\textit{Department of Computer Science}\\
        \textit{Aalto University}, Espoo, Finland}
}

\maketitle

\begin{abstract}
Lattice surgery, the leading approach to fault-tolerant computation on surface codes, is naturally expressed by ZX diagrams, which makes ZX simplification a candidate first stage of lattice-surgery compilation. We present \PZX{}, which stores ZX diagrams in a relational database and implements the \fr{} routine of PyZX as set-based SQL procedures with candidate selection inside the queries. On circuits with up to 250,000 gates, \PZX{} is up to $176\times$ faster than PyZX, is faster than QuiZX (written in Rust) on the largest adder, multiplier and IQP circuits, and produces the fewest edges on all but one circuit. On circuits with up to 200 qubits, when compiled with TopoLS, the space-time volumes resulting from PandoraZX are smaller than the ones from PyZX (14 out of 18 circuits) and from QuiZX (12 out of 17). The source code is open sourced at \url{https://github.com/ioanamoflic/pandora/tree/pandorazx}.
\end{abstract}

\begin{IEEEkeywords}
quantum compilation, ZX calculus, lattice surgery, fault tolerance, relational databases, scalability
\end{IEEEkeywords}

\section{Introduction}
Fault-tolerant quantum computers will run circuits that are orders of magnitude larger than those executed on current noisy devices~\cite{Preskill2018,Campbell2017,Devitt2013}. In the leading architecture, the surface code~\cite{Fowler2012}, each logical qubit is a patch of physical qubits, and logical operations are performed by \emph{lattice surgery}, which merges and splits patches~\cite{Horsman2012,Litinski2019Game,Chatterjee2025LSDummies}. A compiler therefore arranges these operations in space and time, and the cost of its output is the \emph{space-time volume}, the number of code blocks it occupies, which determines both the number of physical qubits and the run time.

\begin{figure}[t]
\centering
\includegraphics[width=\columnwidth]{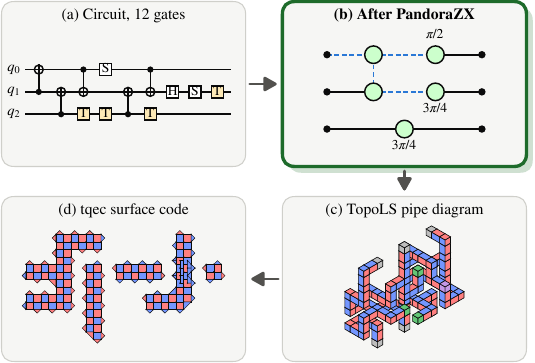}
\caption{Lattice-surgery compilation flow on a three-qubit example. (a)~Input circuit with 12 gates, four of which are T gates. (b)~ZX diagram after \PZX{}: the 17 spiders and 25 edges of the input diagram are reduced to 5 spiders and 9 edges, and the T gates merge into two phases of $3\pi/4$. (c)~3D pipe diagram produced by TopoLS~\cite{Zhou2026TopoLS} from the circuit extracted from~(b), with a space-time volume of 105 blocks; grey cubes are inputs and outputs, green and purple cubes S and T injection sites. (d)~One round of stabilizer measurements of the distance-3 surface-code circuit generated by tqec~\cite{Suau2026tqec} from~(c) (591 qubits, 1,654 detectors); red/blue plaquettes are X/Z stabilizers.}
\label{fig:flow}
\vspace{-5mm}
\end{figure}

The ZX calculus~\cite{Coecke2008,Coecke2011,Wetering2020} represents a quantum computation as a graph of \emph{spiders} connected by edges, together with rewrite rules that simplify the graph without changing the computation. Lattice surgery is naturally expressed in it~\cite{deBeaudrap2020LS}: each spider becomes a junction of surface-code patches and each edge a connection between two junctions (Fig.~\ref{fig:flow}). TopoLS~\cite{Zhou2026TopoLS} builds on this correspondence to lay out a circuit in three dimensions, tqec~\cite{Suau2026tqec} turns such layouts into surface-code circuits, and other compilers synthesize lattice-surgery subroutines~\cite{Tan2024LaSsynth} or stream very large programs~\cite{Watkins2024Liblsqecc}. Compilation for surface-code architectures has been studied from many angles, including communication between logical qubits~\cite{JavadiAbhari2017Comm}, the mapping of lattice-surgery circuits~\cite{Lao2018Mapping}, magic-state distillation~\cite{Ding2018MSFU,Litinski2019MSD}, compact logical-qubit architectures~\cite{Duckering2020VLQ}, routing lattice-surgery operations as edge-disjoint paths~\cite{Beverland2022EDP}, dependency-aware scheduling of surface-code operations~\cite{Molavi2025Dependency}, and lattice-surgery compilation with pipe diagrams beyond the surface code~\cite{Herzog2025Beyond,Herzog2026Pipe,Herzog2026Movable}.

ZX simplification is thus a natural first stage of lattice-surgery compilation: a diagram with fewer spiders and fewer edges has fewer junctions to place and fewer connections to route, and can be laid out in a smaller space-time volume. Since fault-tolerant programs contain millions to billions of gates~\cite{Gidney2021RSA}, this stage must scale to very large diagrams. The state-of-the-art ZX software is PyZX~\cite{Kissinger2020,PyZX}, whose \fr{} routine is the reference simplification procedure, and QuiZX~\cite{QuiZX}, a Rust port of PyZX designed for optimization and high-performance classical simulation~\cite{Kissinger2022Sim}. Both keep the whole diagram in memory and apply rewrites one match at a time.

Pandora~\cite{Moflic2025} takes a different approach for gate-based circuits: it stores a circuit in a relational database, decomposes and optimizes it with set-based queries that run in parallel, which scales to circuits with billions of gates. It was benchmarked on utility-scale circuits such as Shor's algorithm. We present \PZX{}, a port of Pandora to ZX diagrams. \PZX{} stores a diagram in PostgreSQL tables and implements the complete \fr{} procedure of PyZX as database procedures, so the diagram never leaves the database. A diagram contains many places where the same rule applies, and each procedure finds and rewrites all of them with a few set-based queries instead of one spider at a time. Where matches overlap, the queries also decide which ones to apply, and this choice keeps the number of edges low. Treating rewriting as relational queries has precedent in classical compilers: relational e-matching finds the matches of rewrite rules with database joins, faster than graph traversal~\cite{Zhang2022RelEMatch,Zhang2023egglog}. 

The contributions of this paper are:
\begin{itemize}
  \item \textbf{\PZX{}}, to our knowledge the first relational database engine for ZX simplification: it implements the complete \fr{} procedure of PyZX as set-based PL/pgSQL procedures and simplifies diagrams of circuits with hundreds of thousands of gates.
  \item \textbf{Candidate selection within SQL}: overlapping matches are resolved in bulk, pivots are applied in order of increasing cost, and all valid gadget pivots are applied in one pass. We show that these choices explain why \PZX{} produces fewer edges than PyZX.
  \item \textbf{An evaluation} against PyZX and QuiZX on four circuit families with up to 250,000 gates. \PZX{} is up to $176\times$ faster than PyZX and faster than QuiZX on the largest adders, multipliers and IQP circuits. It produces the fewest edges on all but one circuit, whereas QuiZX can multiply the number of edges, e.g.\ from under a hundred thousand to over five million on a 512-bit adder. With TopoLS, PandoraZX yields smaller volumes than PyZX on 14 out of 18 circuits and than QuiZX on 12 out of 17.

\end{itemize}

\section{Background and Related Work}
\label{sec:background}

\textbf{ZX diagrams.} A ZX diagram is an undirected graph~\cite{Coecke2008,Coecke2011,Wetering2020} whose vertices are Z and X \emph{spiders}, each carrying a phase, together with input and output boundary vertices. Edges are either regular or Hadamard edges. Every quantum circuit has a direct translation into a ZX diagram; for example, a CNOT gate corresponds to a Z spider connected to an X spider.

\begin{figure}[t]
\centering
\includegraphics[width=\columnwidth]{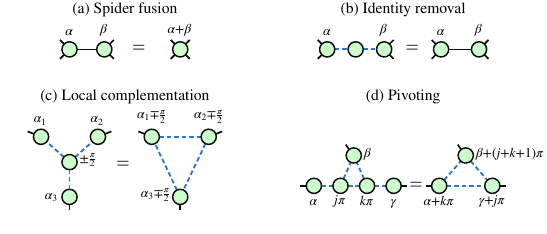}
\caption{ZX rewrite rules: Z spiders (green), Hadamard edges (blue, dashed) and regular edges (black); short black edges denote connections to the rest of the diagram. (a)~Spider fusion. (b)~Identity removal. (c)~Local complementation: the edges among the neighbours are complemented. (d)~Pivoting on spiders with phases $j\pi$ and $k\pi$: the edges between the three groups of neighbours are complemented.}
\label{fig:rules}
\end{figure}

\textbf{Simplification.} Local rewrite rules reduce a diagram while preserving its linear map up to a nonzero scalar (Fig.~\ref{fig:rules}): \emph{spider fusion} merges two connected spiders of the same color, \emph{identity removal} removes a phase-free spider with two neighbours, \emph{local complementation} removes a spider with phase $\pm\pi/2$ and complements the edges among its neighbours, and \emph{pivoting} removes two connected spiders with phase $0$ or $\pi$ and complements the edges between their neighbourhoods~\cite{Duncan2020,Kissinger2020a}. The \fr{} routine of PyZX combines these rules with phase-gadget, copy and supplementarity rules until no rule matches; the less expensive \bs{} applies only spider fusion and identity removal. QuiZX's \fs{} repeats Clifford simplification, phase-gadget fusion and a $\pi$-copy that clears $\pi$ phases from the centres of phase gadgets, without the copy and supplementarity passes of PyZX.

All rules are local, so distant matches can be rewritten simultaneously. Local complementation and pivoting, however, toggle many edges among neighbouring spiders: when matches overlap, the result depends on which is applied first, and two implementations of the same routine can produce very different diagrams. Since optimizing quantum circuits is hard in general~\cite{Wetering2023}, such strategies matter.

\textbf{Related work.} Quantum compilers and toolkits such as ScaffCC~\cite{JavadiAbhari2015ScaffCC} and BQSKit~\cite{Niu2024BQSKit}, optimal layout synthesis~\cite{Tan2020OLSQ}, Paulihedral~\cite{Li2022Paulihedral}, the compilation of conditional gates~\cite{Huang2024Conditional} and circuit superoptimizers~\cite{Xu2022,Xu2023,Li2024,Albarghouthi2026} operate on circuits held in memory. The closest work to ours, ZX-DB~\cite{Uotila2025ZXDB}, expresses individual ZX rules as openCypher queries for the Memgraph graph database, but does not implement \fr{}. Pandora~\cite{Moflic2025} stores circuits in PostgreSQL and outperforms Qiskit~\cite{Qiskit} and TKET~\cite{Sivarajah2020tket} on large circuits in terms of speed, but does not support ZX diagrams.

\textbf{Lattice surgery.} Lattice-surgery operations can be expressed as ZX diagrams~\cite{deBeaudrap2020LS}. In a surface-code layout, each junction has at most four ports, so spiders with more legs are split into chains of smaller spiders by reversing spider fusion~\cite{deBeaudrap2020LS,Zhou2026TopoLS}. Before layout, TopoLS only fuses spiders up to four legs~\cite{Zhou2026TopoLS}. A stronger simplification such as \fr{} reduces the diagram much further, but it also removes the qubit wires of the circuit, on which current layout tools rely (Section~\ref{sec:eval}); a circuit can be recovered efficiently only if the diagram keeps a suitable flow~\cite{Backens2020}, and the problem is \#P-hard in general~\cite{Beaudrap2022}.

\section{PandoraZX}
\label{sec:pandorazx}

\PZX{} keeps a ZX diagram in a relational database and rewrites it with set-based SQL queries. We describe its data model, the bulk application of rules, the resolution of overlapping matches within SQL (Alg.~\ref{alg:lcomp} and~\ref{alg:pivot}), the full simplification and its verification.

\textbf{Data model.} \PZX{} extends Pandora with two tables. The vertex table stores an identifier, the vertex type and the phase as a multiple of $\pi$, with indexes on the phase classes used by the rules (zero, Pauli, proper Clifford and Clifford). The edge table stores an identifier, the edge type and the two endpoints, once per edge from the smaller to the larger identifier; each endpoint encodes the vertex identifier and type in one integer, so most queries filter by type without a join. The schema is deliberately minimal, because rewriting deletes and inserts many rows and every index slows this down. Circuits enter through Pandora and are converted into ZX tables in a single pass inside the database.

\textbf{Set-based rewrites.} All rules are PL/pgSQL procedures designed to apply \emph{many independent rewrites in a single database operation}, so that the work is done by the query planner rather than by an interpreted loop. Converting X spiders to Z spiders takes one \texttt{UPDATE} of the vertices and one of their edges. Identity removal uses a recursive common table expression (CTE) to find complete chains of phase-free spiders with two neighbours and replaces each chain by one edge; spider fusion finds connected groups of same-color spiders and fuses each group. Neither rule needs an overlap test, because each chain or group is processed as a whole. A shared helper reconnects vertices and keeps the graph simple by removing self-loops and merging or cancelling parallel edges.

\begin{algorithm}[t]
\caption{Local complementation in \PZX{}.}
\label{alg:lcomp}
\small
\algrenewcommand\algorithmicindent{0.8em}
\begin{algorithmic}[1]
\Require vertex and edge tables of a ZX diagram
\Ensure diagram without interior spiders of phase $\pm\pi/2$
\Loop
  \LState{\sqlop{Select} \emph{cand} $\gets$ interior Z spiders with phase $\pm\pi/2$;\label{line:lc-cand}}
  \State \textbf{if} \emph{cand} is empty \textbf{then return};
  \Repeat
    \LState{\sqlop{Select} \emph{sel} $\gets$ spiders in \emph{cand} without a lower-numbered neighbour in \emph{cand};\label{line:lc-min}}
    \State \sqlop{Add} \emph{sel} to \emph{chosen};
    \State \sqlop{Remove} \emph{sel} and its neighbours from \emph{cand};
  \Until{\emph{sel} is empty}
  \LState{\sqlop{Subtract} the \emph{chosen} phases from their neighbours;\label{line:lc-phase}}
  \State \sqlop{Delete} the \emph{chosen} spiders and their edges;\label{line:lc-remove}
  \LState{\sqlop{Toggle} every edge between two neighbours shared by an odd number of \emph{chosen} spiders;\label{line:lc-toggle}}
\EndLoop
\end{algorithmic}
\end{algorithm}

\textbf{Candidate selection.} Local complementation and pivoting modify the neighbourhood of each match, so overlapping matches cannot be applied independently; \PZX{} resolves them within SQL. For local complementation (Alg.~\ref{alg:lcomp}), the candidates are interior Z spiders with phase $\pm\pi/2$ (line~\ref{line:lc-cand}).

A single query with \texttt{NOT EXISTS} selects every candidate without a lower-numbered candidate among its neighbours (line~\ref{line:lc-min}). These local minima are pairwise non-adjacent and can be rewritten together. The minima and their neighbours are removed from the candidate set, and the selection repeats until the set is empty, which yields a maximal set of non-adjacent candidates with one query per round. 

The candidate set is rewritten in three steps: a grouped sum updates the phases of all neighbours (line~\ref{line:lc-phase}), the selected spiders are deleted (line~\ref{line:lc-remove}), and an edge between two neighbours is toggled if an odd number of selected spiders are adjacent to both endpoints, a single \texttt{GROUP BY} with \texttt{HAVING COUNT(*) \% 2 = 1} (line~\ref{line:lc-toggle}). The procedure repeats while new candidates appear.

For pivoting (Alg.~\ref{alg:pivot}), one query collects all candidate pairs, i.e.\ Hadamard edges between two interior Z spiders with phase $0$ or $\pi$, and sorts them by $(\deg u-1)(\deg v-1)$, which bounds the number of edges a pivot can toggle (line~\ref{line:pv-cand}). Since a pivot changes the neighbourhoods of nearby candidates, \PZX{} applies the pivots one at a time from the cheapest to the most expensive, re-checking each against the current diagram (line~\ref{line:pv-check}). Each pivot is itself set-based: one statement classifies the neighbours into those of $u$ only, of $v$ only and of both (line~\ref{line:pv-split}), one updates their phases, and one toggles all edges between different classes. Pivots with one boundary neighbour follow the same steps but keep one vertex to reconnect the boundary. Gadget pivots, which pair a Pauli spider with a non-Clifford neighbour whose phase moves into a new phase gadget, are applied in identifier order: one pass visits all candidates and applies every gadget pivot that is still valid when it is reached. PyZX, in contrast, applies pivot matches in the iteration order of a hash set, and only one batch of non-overlapping gadget pivots per round of \fr{}; QuiZX applies matches in the order in which it traverses the graph. Neither tool ranks matches by cost.

\textbf{Full simplification.} \PZX{} implements the composite routines of PyZX in the same rule order: \bs{}, interior Clifford simplification, Clifford simplification and \fr{}, which adds the phase-gadget, copy, supplementarity and gadget-pivot rules. This makes \PZX{} directly comparable with PyZX; QuiZX's \fs{} is the closest available routine. \PZX{} accepts Z and X spiders of arbitrary phase, regular and Hadamard edges and boundary vertices, which covers all circuits considered here, and rejects other generators such as H-boxes. It does not track global scalars, so its rewrites, like the checks below, hold up to a nonzero scalar.

\textbf{Verification.} Every rewrite procedure has unit tests on hand-built diagrams. End to end, we extracted a circuit from the output of \PZX{} and compared it with the original circuit by tensor circuit simulation up to a global scalar (up to 10 qubits) or with QCEC~\cite{burgholzerQCECJKQTool2021}. We verified hundreds of random Clifford+T circuits, smaller circuits of the suite of Nam et al.~\cite{Nam2018,Ross2017Optimizer}, generated VBE, IQP and QFT circuits, and all circuits of the layout comparison in Section~\ref{sec:eval}. In every case, the extracted circuit is equivalent to the original.

\begin{algorithm}[t]
\caption{Pivoting in \PZX{}.}
\label{alg:pivot}
\small
\algrenewcommand\algorithmicindent{0.8em}
\begin{algorithmic}[1]
\Require vertex and edge tables of a ZX diagram
\Ensure diagram without interior pivot pairs
\LState{\sqlop{Select} \emph{P} $\gets$ Hadamard edges $(u, v)$ between interior Z spiders with phase $0$ or $\pi$, ordered by $(\deg u-1)(\deg v-1)$;\label{line:pv-cand}}
\ForEach{$(u, v)$ in \emph{P}}
  \LState{\textbf{if} $(u, v)$ no longer meets this condition \textbf{then continue};\label{line:pv-check}}
  \LState{\sqlop{Classify} the neighbours of $u$ and $v$ as adjacent to $u$ only, to $v$ only or to both;\label{line:pv-split}}
  \State \sqlop{Update} the phases of the neighbours by class;
  \State \sqlop{Toggle} all edges between neighbours of different classes;
  \State \sqlop{Delete} $u$, $v$ and their edges;\label{line:pv-remove}
\EndForEach
\end{algorithmic}
\end{algorithm}

\section{Results}
\label{sec:eval}

We compare the \fr{} of \PZX{} with the \fr{} of PyZX~0.10.4~\cite{PyZX} and the \fs{} of QuiZX~0.4.0~\cite{QuiZX}, and refer to all three as full simplification. \PZX{} runs on PostgreSQL~18 in Docker with its default configuration, and the parallel and distributed execution of Pandora~\cite{Moflic2025} is disabled. Every simplification runs on a single core and needs about 1\,GB of memory at most, so although we used a server (two 96-core AMD EPYC~9684X, 1.5\,TB), all experiments can be reproduced on a laptop. All tools start from the same circuit, and we measure only the simplification time. For each tool and family, we increase the circuit size until simplification exceeds \timelimit{} or circuit loading exceeds \loadlimit{}. Each point is the mean of three runs, except the run that exceeds the limit, which is measured once.

\textbf{Metrics.} We compare runtime and the number of spiders and edges after simplification. Apart from the layout experiment at the end of this section, we do not extract circuits. Edges matter as much as spiders: splitting a spider with $d$ legs requires at least $(d-2)/2$ four-port junctions, so a diagram with $E$ edges, $S$ spiders and $n$ qubits needs at least $E-S-n$ junctions in any layout, with or without circuit extraction.

\textbf{Benchmarks.} We use four families: binary adders and GF$(2^n)$ multipliers from the suite of Nam et al.~\cite{Nam2018,Ross2017Optimizer}, arithmetic building blocks of fault-tolerant algorithms such as Shor's algorithm with many T gates, and VBE ripple-carry adders and IQP circuits generated with Qiskit~\cite{Qiskit}; IQP circuits produce dense diagrams with many phase gadgets. The circuits range from a few gates to about 400,000 gates.

\begin{figure*}[t]
\centering
\includegraphics[width=\textwidth]{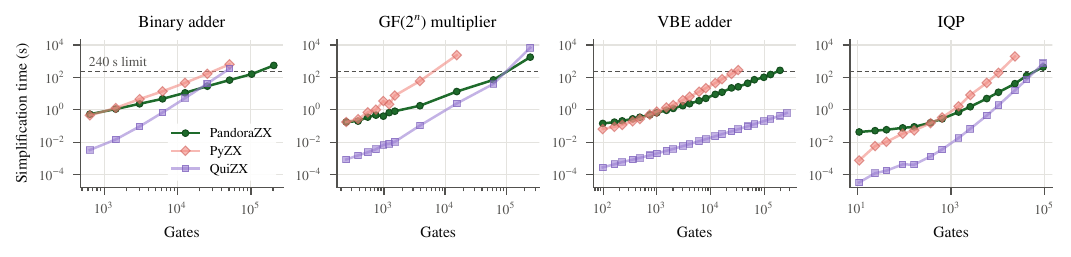}
\caption{Runtime of full simplification (\fr{} for \PZX{} and PyZX, \fs{} for QuiZX; log--log scale). The dashed line marks the \timelimit{} limit; each tool stops after its first run above it (QuiZX stops on VBE adders because its loading exceeds \loadlimit{}). The runtime of \PZX{} grows more slowly than that of PyZX (all circuit families) and of QuiZX (adders, multipliers and IQP circuits).}
\label{fig:runtime}
\end{figure*}

\textbf{Scalability.} Every database call has a fixed cost, so \PZX{} is slower on small circuits, but its runtime grows much more slowly than that of PyZX (Fig.~\ref{fig:runtime}). It overtakes PyZX on every family after a few hundred to about a thousand gates. On the largest circuits completed by both tools, it is about $10\times$ faster on adders and VBE adders, about $50\times$ on IQP circuits and $176\times$ on GF multipliers, where PyZX needs about 40 minutes and \PZX{} 13 seconds.

\PZX{} also overtakes QuiZX on adders, GF multipliers and IQP circuits as they grow. It is five times faster on the 512-bit adder, completes the 2048-bit adder with about 200,000 gates in nine minutes, and is almost $4\times$ and $2\times$ faster on the largest GF multiplier and IQP circuit. On VBE adders, QuiZX remains faster, at the cost of larger diagrams. In general, QuiZX is faster on small circuits.

\begin{figure*}[t]
\centering
\includegraphics[width=\textwidth]{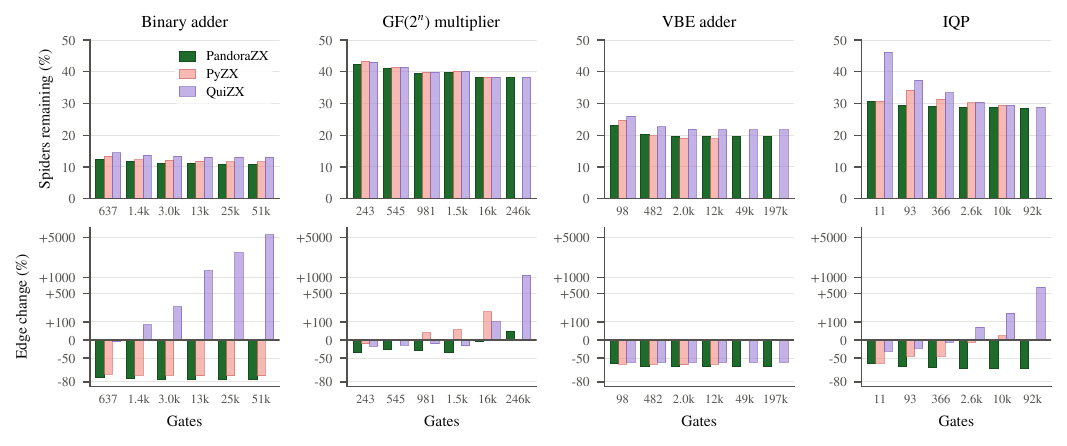}
\caption{Spiders after full simplification, as a percentage of the input (top; lower is better), and change in the number of edges (bottom; logarithmic in the output-to-input ratio), for six sizes per circuit family. A missing PyZX bar means that PyZX exceeded the time limit. \PZX{} leaves the fewest spiders on adders, GF multipliers and IQP circuits, and the fewest edges on all but the smallest VBE adder.}
\label{fig:quality}
\end{figure*}

\textbf{Diagram size.} All three tools remove a similar share of spiders, from about 60\% on GF multipliers to almost 90\% on adders (Fig.~\ref{fig:quality}); \PZX{} removes at least as many as the others, except for under one percentage point on VBE adders.

The number of edges differs much more. \PZX{} removes about 60--80\% of the edges on adders, VBE adders and IQP circuits at every size, whereas the output of QuiZX grows with the circuit size: for the 512-bit adder, it has over 50 times as many edges as its input and over $200\times$ more than \PZX{}. By the bound above, a layout of this adder needs at least about 11 thousand junctions after \PZX{}, 13 thousand after PyZX and over five million after QuiZX. PyZX also increases the number of edges on GF multipliers and large IQP circuits. On GF multipliers, the hardest family for all tools, \PZX{} still keeps almost $9\times$ fewer edges than QuiZX on the largest one. Overall, \PZX{} produces the fewest edges on every circuit except the smallest VBE adder, and even on the largest VBE adder, where QuiZX is fastest, QuiZX leaves almost 20\% more edges.

\begin{table*}[t]
\centering
\caption{TopoLS comparison: edges after full simplification with PyZX, QuiZX and \PZX{} (PanZX), CNOTs of the circuit extracted from each diagram, and space-time volume in thousands of blocks (mean of three seeds) of the original and the extracted circuits; $n$ is the number of qubits. Top: small circuits, four qubits per row of the footprint; bottom: larger circuits, $\lceil\sqrt{n}\,\rceil$ per row. Bold: fewest edges, fewest CNOTs and smallest volume; a dash marks a run that did not finish within 4\,h.}
\label{tab:topols}
\scriptsize
\renewcommand{\arraystretch}{0.92}
\setlength{\aboverulesep}{0.3ex}\setlength{\belowrulesep}{0.4ex}
\begin{tabular*}{\textwidth}{@{\extracolsep{\fill}}lrrrrrrrrrrr@{}}
\toprule
 & & \multicolumn{3}{c}{Edges} & \multicolumn{3}{c}{CNOTs} & \multicolumn{4}{c}{Volume ($10^3$ blocks)} \\
\cmidrule(lr){3-5}\cmidrule(lr){6-8}\cmidrule(lr){9-12}
Circuit & $n$ & PyZX & QuiZX & PanZX & PyZX & QuiZX & PanZX & Orig. & PyZX & QuiZX & PanZX \\
\midrule
tof\_3 & 5 & 58 & 60 & \textbf{46} & 26 & \textbf{22} & 23 & 1.56 & 1.51 & 1.38 & \textbf{1.32} \\
tof\_4 & 7 & 98 & 91 & \textbf{74} & 42 & 35 & \textbf{34} & 2.70 & 2.71 & 2.44 & \textbf{2.19} \\
tof\_5 & 9 & 129 & 122 & \textbf{102} & 59 & 51 & \textbf{45} & 5.36 & 4.91 & 4.64 & \textbf{3.97} \\
barenco\_tof\_3 & 5 & 69 & 72 & \textbf{55} & 34 & 28 & \textbf{18} & 2.28 & 1.94 & 2.02 & \textbf{1.59} \\
barenco\_tof\_4 & 7 & 130 & 130 & \textbf{103} & 52 & \textbf{48} & 50 & 4.50 & 3.77 & \textbf{3.35} & 3.57 \\
barenco\_tof\_5 & 9 & 180 & 190 & \textbf{154} & \textbf{68} & 73 & 72 & 9.20 & 6.17 & \textbf{5.88} & 6.62 \\
mod5\_4 & 5 & 46 & 50 & \textbf{38} & \textbf{20} & 30 & 26 & 2.34 & \textbf{0.84} & 1.26 & 1.09 \\
vbe\_adder\_3 & 10 & 139 & 133 & \textbf{122} & \textbf{71} & 72 & 77 & 6.38 & \textbf{4.56} & 5.14 & 6.59 \\
rc\_adder\_6 & 14 & 247 & \textbf{225} & 240 & 103 & 114 & \textbf{79} & 10.4 & 8.88 & 10.4 & \textbf{8.13} \\
mod\_mult\_55 & 9 & 180 & 170 & \textbf{133} & 89 & 86 & \textbf{74} & \textbf{4.68} & 6.01 & 5.78 & 5.42 \\
GF$(2^{4})$ & 12 & 391 & 355 & \textbf{281} & 296 & \textbf{250} & 264 & \textbf{12.6} & 17.3 & 14.9 & 16.7 \\
mod\_red\_21 & 11 & 393 & \textbf{353} & 366 & 149 & 152 & \textbf{110} & 12.0 & 11.2 & 11.9 & \textbf{9.77} \\
\midrule
Adder8 & 23 & 307 & 1{,}077 & \textbf{276} & 160 & 373 & \textbf{114} & 54.0 & 22.6 & 40.2 & \textbf{17.6} \\
Adder16 & 47 & 666 & 4{,}677 & \textbf{588} & 331 & 1{,}295 & \textbf{314} & 225 & \textbf{82.5} & 240 & 84.2 \\
Adder32 & 95 & 1{,}422 & 19{,}557 & \textbf{1{,}212} & 781 & 5{,}137 & \textbf{693} & 935 & 383 & 1{,}425 & \textbf{363} \\
Adder64 & 191 & 2{,}858 & 80{,}037 & \textbf{2{,}460} & 1{,}540 & 16{,}794 & \textbf{1{,}407} & -- & 1{,}439 & -- & \textbf{1{,}357} \\
GF$(2^{8})$ & 24 & 2{,}402 & 1{,}569 & \textbf{1{,}228} & 1{,}473 & \textbf{1{,}117} & 1{,}298 & \textbf{92.6} & 151 & 119 & 133 \\
GF$(2^{16})$ & 48 & 12{,}475 & 9{,}468 & \textbf{5{,}488} & 7{,}452 & 7{,}215 & \textbf{6{,}734} & \textbf{713} & 1{,}287 & 1{,}242 & 1{,}142 \\
\bottomrule
\end{tabular*}
\end{table*}

\textbf{Effect on the lattice-surgery layout.} To test whether smaller diagrams lead to smaller layouts, we compiled circuits with TopoLS~\cite{Zhou2026TopoLS}. TopoLS places spiders along the qubit wires of a circuit, which a diagram after \fr{} no longer has, so we extract a circuit from the output of each tool in the same way (with the extraction of PyZX~\cite{Backens2020}) and use the original circuit as a baseline; all extracted circuits are equivalent to the original. Table~\ref{tab:topols} reports the space-time volume of the layouts, averaged over three TopoLS seeds, for 12 small circuits from the suite of Nam et al. and for adders and GF multipliers with up to almost 200 qubits.

\PZX{} gives the smallest volume of the three tools on 10 of the 17 circuits that all tools completed. Its volumes are smaller than those of PyZX on 14 of 18 circuits, by up to 22\%, and smaller than those of QuiZX on 12 of 17, by up to 75\%, in most cases for every seed. The largest gains occur on adders, where QuiZX leaves over 30 times more edges, which extraction turns into many more CNOTs and up to four times larger volumes.

The volume follows the extracted circuit rather than the diagram. In most cases, the tool with the fewest CNOTs also has the smallest volume. Extraction is a heuristic that depends on the vertex numbering. Over random renumberings, the CNOT count of a small circuit varies by about a factor of two. Its median, however, stays lower for \PZX{} than for PyZX on almost all of them. On GF multipliers, extraction adds CNOTs for every tool, and the original circuit keeps the smallest volume. On most circuits, the smaller diagrams of \PZX{} carry over to smaller layouts.

\section{Discussion}
\label{sec:discussion}

\begin{figure}[t]
\centering
\includegraphics[width=\columnwidth]{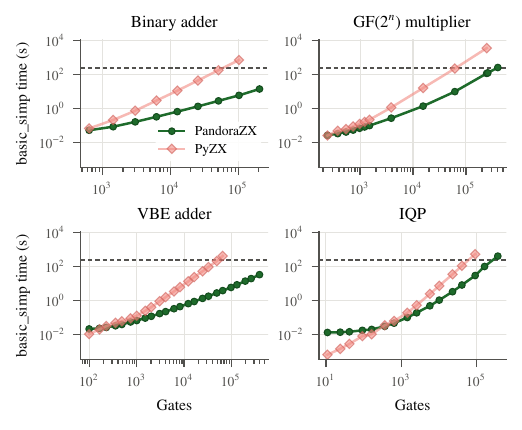}
\caption{PandoraZX vs PyZX: \bs{} runtime. The dashed line marks the \timelimit{} limit.}
\label{fig:basic}
\end{figure}

Section~\ref{sec:eval} showed that the runtime of \PZX{} grows more slowly than that of PyZX and QuiZX on most families and that its diagrams have the fewest edges. In this section, we first show that the speedup also holds for basic simplification and compare \PZX{} with ZX-DB, the other database-based ZX tool. We then identify, with an ablation, the design choices that let \PZX{} retain fewer edges, and discuss why the database suits this schedule.

\textbf{Full and basic simplification.} QuiZX~0.4.0 provides no \bs{} in its Python interface, so \bs{} is compared with PyZX only (Fig.~\ref{fig:basic}). Both tools produce diagrams of exactly the same size on all four families. PyZX is faster on small circuits, and \PZX{} becomes faster after a few hundred gates, with a speedup that grows with the circuit size, to roughly 20 to 120 times on the largest circuits completed by both tools.

\textbf{Comparison with ZX-DB.} ZX-DB~\cite{Uotila2025ZXDB} reports speedups over PyZX for independent rules, but lags behind PyZX for dependent rules such as spider fusion and identity removal, because selecting non-overlapping matches with a sequential \texttt{reduce} takes most of the query time. \PZX{} avoids this bottleneck with recursive CTEs and grouping, which rewrite complete chains and groups of spiders at once without an overlap filter; its \bs{}, which consists of exactly these two rules, is one to two orders of magnitude faster than PyZX on the largest common circuits. Moreover, ZX-DB evaluates individual rules, whereas \PZX{} implements the complete \fr{}.

\begin{table}[t]
\centering
\caption{Output edges and time (median of three runs) of \PZX{} with pivots ordered by cost (PanZX) or by identifier (PanZX-id), and output edges of PyZX; a dash marks a circuit beyond the time limit of PyZX.}
\label{tab:ablation}
\footnotesize
\setlength{\tabcolsep}{3pt}
\begin{tabular}{@{}lrrrrr@{}}
\toprule
 & \multicolumn{3}{c}{Edges} & \multicolumn{2}{c}{Time (s)} \\
\cmidrule(lr){2-4}\cmidrule(l){5-6}
Circuit & PanZX & PanZX-id & PyZX & PanZX & PanZX-id \\
\midrule
Adder, 64 bit & \textbf{2{,}460} & 2{,}993 & 2{,}858 & 4.7 & 5.4 \\
Adder, 128 bit & \textbf{4{,}956} & 6{,}098 & 5{,}703 & 11.0 & 12.4 \\
Adder, 256 bit & \textbf{9{,}948} & 12{,}063 & 11{,}572 & 25.5 & 30.7 \\
GF$(2^{16})$ mult. & \textbf{5{,}488} & 6{,}523 & 12{,}475 & 1.8 & 3.7 \\
GF$(2^{32})$ mult. & \textbf{26{,}271} & 36{,}598 & 84{,}169 & 13.4 & 73.1 \\
GF$(2^{64})$ mult. & \textbf{96{,}608} & 208{,}379 & -- & 68.8 & 1{,}780 \\
IQP, 32 qubits & \textbf{1{,}552} & \textbf{1{,}552} & 4{,}239 & 1.5 & 1.5 \\
IQP, 48 qubits & \textbf{3{,}480} & \textbf{3{,}480} & 12{,}173 & 4.9 & 4.9 \\
IQP, 64 qubits & \textbf{6{,}176} & \textbf{6{,}176} & 21{,}825 & 11.8 & 11.9 \\
\bottomrule
\end{tabular}
\end{table}

\textbf{Why \PZX{} retains fewer edges.} \PZX{} and PyZX apply the same rules in the same sequence of passes and remove almost the same number of spiders, so the difference in edges comes from the matches each pass applies. The reduction for \PZX{} comes down to two design choices. 

The first is the schedule of gadget pivots. A gadget pivot removes a Pauli spider and a non-Clifford neighbour, whose phase moves into a new phase gadget, and complements the connections between their neighbourhoods. PyZX applies one batch of non-overlapping gadget pivots per round of \fr{} and defers the others until the Clifford and gadget-fusion passes have changed the diagram; \PZX{} applies every gadget pivot that is still valid in a single pass. On GF$(2^{8})$, this pass applies almost twice as many gadget pivots as the first batch of PyZX, and \PZX{} finishes after a single round, whereas PyZX needs about ten rounds, during which its number of edges almost doubles.

The second is the order of pivots (Table~\ref{tab:ablation}). Ordered by identifier instead of cost, \PZX{} keeps about a fifth more edges on adders, more than PyZX. On GF multipliers, it keeps up to twice as many. It also becomes slower, by over an order of magnitude on the largest multiplier, since larger intermediate diagrams make later rewrites costlier. On IQP circuits, the order makes no difference. Repeated runs give identical outputs and similar runtimes. Pivot order thus explains the advantage of \PZX{} on adders; on GF multipliers both choices contribute, and on IQP circuits, where the order makes no difference, the gadget-pivot schedule explains it. Both choices are tailored to a relational database engine: each pass starts from one query over all candidates, which also yields the degrees for the cost order, and since every database call has a fixed cost, finishing the gadget pivots in one round instead of about ten saves many queries. For QuiZX, the schedule of \fs{} is a further factor.

\section{Conclusion}

We presented \PZX{}, a ZX rewrite engine built on a relational database that implements the complete \fr{} procedure of PyZX as set-based SQL procedures. On circuits with up to 250,000 gates, it is up to $176\times$ faster than PyZX, is faster than QuiZX on the largest adders, multipliers and IQP circuits, and produces the fewest edges on all but one circuit, owing to its pivot order and gadget-pivot rewriting schedule; with TopoLS, these smaller diagrams lead to smaller volumes on most circuits. These properties make \PZX{} a promising front end for lattice-surgery compilation of utility-scale quantum algorithms.

All results were obtained with one database instance and without additional parallelism. We expect parallel execution to speed up ZX simplification substantially compared with the single-threaded results reported here. We also plan to split spiders into four-port junctions identically for all tools and to develop a layout step for simplified diagrams without qubit wires, so that \PZX{} connects to TopoLS and tqec without circuit extraction.

\section*{Acknowledgement}
This research was sponsored by the State of Maryland through the QSANDRA program at the University of Maryland’s Applied Research Laboratory for Intelligence and Security (ARLIS). We acknowledge the financial support of the Finnish Ministry of Education and Culture through the Quantum Doctoral Education Pilot Program (QDOC VN/3137/2024-OKM-4) and the Research Council of Finland through the Finnish Quantum Flagship project (Aalto 358877).

\clearpage
\bibliographystyle{IEEEtran}
\bibliography{__main}

\end{document}